\documentclass[reprint,nofootinbib,pra,preprintnumbers,superscriptaddress,floatfix]{revtex4-2}
\usepackage{amsmath,amssymb,amsfonts,amsthm}
\usepackage{microtype}
\usepackage{graphicx}
\graphicspath{{./fig/}}
\usepackage{xcolor}
\usepackage{ninecolors}
\usepackage{orcidlink}
\usepackage{hyperref}
\hypersetup{unicode, pdfprintscaling=None, breaklinks, colorlinks=true,
  linkcolor=azure5, citecolor=azure5, filecolor=magenta, urlcolor=blue5}
\usepackage[capitalise]{cleveref}
\crefname{section}{Sec.}{Secs.}
\crefname{appendix}{App.}{Apps.}
\crefname{table}{Table}{Tables}
\crefname{lemma}{Lemma}{Lemmas}

\newtheorem{lemma}{Lemma}

\newcommand{\FNAL}{Fermi National Accelerator Laboratory, Batavia, Illinois 60510, USA}
\newcommand{\SQMS}{Superconducting and Quantum Materials System Center (SQMS), Batavia, Illinois 60510, USA}
\newcommand{\Berea}{Department of Physics, Berea College, Berea, Kentucky 40404, USA}

\newcommand{\F}{\mathbb{F}}
\newcommand{\eout}{\epsilon_{\mathrm{out}}}
\newcommand{\Pacc}{P_{\mathrm{acc}}}
\newcommand{\Nraw}{N_{\mathrm{raw}}}
\newcommand{\code}[4]{[[#1,#2,#3]]_{#4}}
\newcommand{\ket}[1]{|#1\rangle}
\newcommand{\RM}{\mathrm{RM}}

\begin{document}
\preprint{FERMILAB-PUB-26-0965-STUDENT-T}

\title{Small sublogarithmic magic-state distillation codes in prime dimension}

\author{Aanha Islam}
\affiliation{\FNAL}
\affiliation{\Berea}

\author{Henry Lamm\,\orcidlink{0000-0003-3033-0791}}
\email{hlamm@fnal.gov}
\affiliation{\FNAL}
\affiliation{\SQMS}

\begin{abstract}
Qudits of prime dimension $p$ allow magic state distillation codes whose overhead exponent $\gamma = \ln(n/k)/\ln d$ is below one. However, for odd $p$ and a diagonal logical gate, nearly all known examples have very large block lengths or require $p \ge 23$. In this work, we show that such codes can be small. We construct $\gamma < 1$ codes with fewer than 2000 qudits at $p = 7$, 17 and 19, which at $p = 7$ is about $10^{8}$ times smaller than earlier constructions. A factory built on the best $p = 7$ code, $[[592,94,8]]_{7}$, reaches $10^{-30}$ with about four times fewer raw magic states than the best previously known codes, and the code has a threshold of at least $1.47\%$. At $p = 3$, 11 and 13, small punctured Reed--Muller codes do not reach $\gamma < 1$ in our searches, and at $p = 11$ and 13 we reach it instead with codes of about $10^4$ qudits. Exact output-error curves, checked against Monte Carlo sampling, show that the gain from $\gamma < 1$ appears mainly at low target errors.
\end{abstract}

\maketitle

\section{Introduction}
\begin{figure*}[t]
\centering
\includegraphics[width=\textwidth]{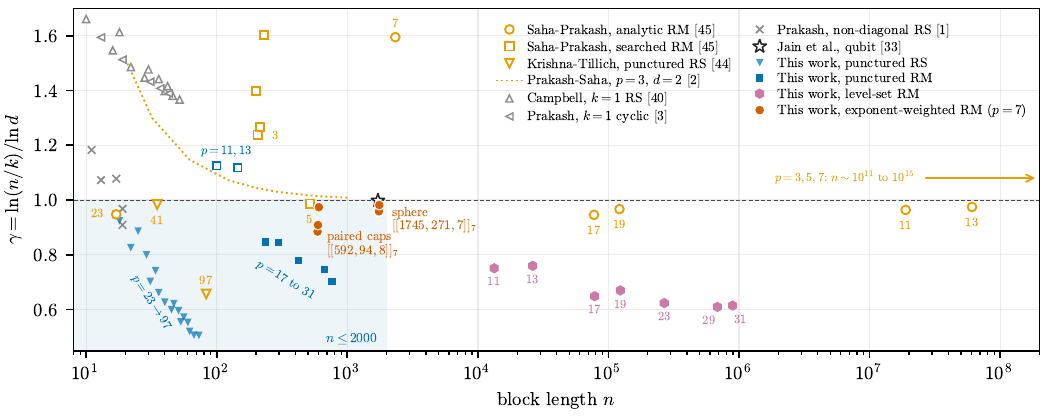}
\caption{Overhead exponent $\gamma$ against block length $n$ for distillation codes in prime dimension $p$, given by the small numbers. Open symbols are earlier codes and filled symbols are from this work, except that the open blue squares are our best punctured Reed--Muller codes at $p = 11$ and 13 (Sec.~\ref{sec:negative}). Crosses are Reed--Solomon codes without a diagonal logical form \cite{prakash2026c}, the dotted curve is the $d = 2$ qutrit family \cite{prakash2025}, and the level-set points at $p = 13$ and 19 are upper bounds on $\gamma$. The shaded region marks $n \le 2000$ and $\gamma < 1$. The arrow marks analytic codes beyond the plotted range, and the best $k=1$ codes at $p = 3$, 5 and 7, with $\gamma$ between 1.8 and 2.2~\cite{prakash2026a,prakash2026b}, lie above it.}
\label{fig:overview}
\end{figure*}
Fault-tolerant quantum computers protect most operations at a low cost in qubits and time. Clifford gates and Pauli measurements have low-cost fault-tolerant implementations on many stabilizer codes, but these operations alone can be simulated efficiently on a classical computer \cite{gottesman1998,gottesman1999}. Universality thus needs one more ingredient, which is usually supplied by magic states that are consumed by gate teleportation \cite{campbell2017}. Magic states prepared directly carry the physical error rate, so they must be purified, and magic state distillation \cite{bravyi2005} was long expected to dominate the cost of a fault-tolerant computer \cite{fowler2012,gidney2021,beverland2022}.

For qubits this expectation has weakened. Litinski showed that careful layouts make distillation need far fewer qubits and time steps than earlier estimates \cite{litinski2019,litinski2019b}. Moreover, magic state cultivation lowers the cost of a qubit $T$ state to roughly that of a CNOT gate \cite{gidney2024,sahay2026}, although later analyses find higher logical error rates at these costs \cite{mehta2026,chan2026,baladagaggioli2026}. Cultivation has also been demonstrated on a superconducting processor \cite{rosenfeld2025}. Neither result is yet available for qudits, where distillation remains the established route to a non-Clifford gate, and this is the setting of our work. On the hardware side, a fault-tolerantly encoded logical qutrit with logical magic-state preparation has been demonstrated with trapped ions \cite{tirler2026}.

A distillation code takes $n$ noisy magic states, measures the stabilizers of a code that admits a transversal non-Clifford gate, and on acceptance returns $k$ states whose error is suppressed to order $\epsilon^d$, where $d$ is the code distance. Applied recursively, the number of raw states per output needed to reach an error $\delta$ scales as $(\log 1/\delta)^{\gamma}$, with
\begin{equation}
\gamma = \frac{\ln(n/k)}{\ln d} .
\label{eq:gamma}
\end{equation}
Thus $\gamma < 1$, called sublogarithmic overhead, is the target \cite{bravyi2012,hastings2018,haah2017,jones2013,haah2018}. The standard two-level qubit protocol, in which 15 blocks of the 15-to-1 code feed one more, consumes 225 raw states per output \cite{bravyi2005,fowler2012}. Since 2024 there are even families with $\gamma \to 0$ at a fixed dimension \cite{wills2025,golowich2025,nguyen2025,cervia2025,prakash2026d,wills2026b,sanjose2026}. However, these codes are long, and a factory needs codes of a few hundred to a few thousand qudits. In this work we take $n \le 2000$ as the limit. For qubits, the smallest known $\gamma < 1$ code that distills $T$ states is $\code{1715}{287}{6}{2}$, with $\gamma = 0.998$ \cite{jain2026}. For $p = 3$, 7, 11, 13, 17 and 19, whether $\gamma < 1$ can be reached at such sizes is still open.

Qudits of prime dimension are a natural setting for this question, since distillation with them has a long history. Howard and Vala defined the qudit analogue $U$ of the qubit $\pi/8$ gate \cite{howard2012,cui2017}. Small codes distill other qutrit magic states \cite{anwar2012,dawkins2015}. Campbell, Anwar and Browne distilled the magic states of $U$ in every prime dimension with quantum Reed--Muller codes \cite{campbell2012,watson2015a}, and Campbell showed that qudits lower the overhead of fault tolerance \cite{campbell2014,anwar2014,watson2015b,ducloscianci2013}. Krishna and Tillich reached $\gamma < 1$ at large primes \cite{krishna2019}, and such codes exist from $p = 23$ onward \cite{saha2025}. Saha and Prakash then showed that punctured Reed--Muller codes give sublogarithmic distillation in all prime dimensions \cite{saha2025}. One of their codes, $\code{519}{106}{5}{5}$, reaches $\gamma = 0.987$, but their other codes for small $p$ are either above $\gamma = 1$ or asymptotically large. Searches at small $p$ have so far stayed above $\gamma = 1$ \cite{prakash2024,prakash2026a,prakash2026b,prakash2025,prakash2020}.

Qudit hardware with $p$ levels is now available in trapped ions \cite{ringbauer2022,hrmo2023,low2025,low2026}, in transmons \cite{wang2025,champion2025,nguyen2024} and in superconducting cavities \cite{kim2025}, where error correction of qudits has passed break-even \cite{brock2025}. Small qudit distillation codes are thus of direct interest \cite{wang2020,kiktenko2025,chakraborty2026}. Qudits are also a natural fit for the simulation of lattice gauge theories \cite{gustafson2021,gustafson2022,gustafson2024,gonzalezcuadra2022,zache2023,meth2025,calajo2024,illa2024}.

In this work, we construct small codes with $\gamma < 1$ at $p = 7$, 17 and 19, where no small codes with a diagonal logical form were known, and we list the Reed--Solomon family for $p \ge 23$. Figure~\ref{fig:overview} compares these codes with earlier ones. The best $p = 7$ codes are exponent-weighted Reed--Muller codes in which every qudit receives $U$ or $U^{-1}$, so that a factory needs only one type of raw magic~state.

This paper is organized as follows. In Sec.~\ref{sec:background} we review the noise model and triorthogonal codes. In Sec.~\ref{sec:codes} we present the new codes, together with evidence that small punctured Reed--Muller codes do not reach $\gamma < 1$ at $p = 3$, 11 and 13. In Sec.~\ref{sec:engine} we compute the performance of the codes, which we test by Monte Carlo sampling in Sec.~\ref{sec:mc}, where we also study correlated outputs and biased noise. We conclude in Sec.~\ref{sec:discussion}.

\section{Background}
\label{sec:background}
A qudit of prime dimension $p$ has basis states $|0\rangle,\dots,|p-1\rangle$ and Pauli operators $X|a\rangle = |a+1\rangle$ and $Z|a\rangle = \omega^{a}|a\rangle$, with $\omega = e^{2\pi i/p}$ and arithmetic modulo $p$ \cite{gottesman1999,hostens2005,debeaudrap2013}. For $p \ge 5$ the gate we distill is the cubic phase gate $U = \sum_a \omega^{a^3}|a\rangle\langle a|$, which is one of the gates of Howard and Vala up to a Clifford gate \cite{howard2012}. Its magic state is $\ket{U} = U|{+}\rangle$, with $|{+}\rangle = p^{-1/2}\sum_a |a\rangle$, and likewise $\ket{U^a} = U^a|{+}\rangle$. At $p = 3$ the gate is $U = \mathrm{diag}(1, \zeta, \zeta^{-1})$ with $\zeta = e^{2\pi i/9}$ \cite{howard2012}.

We assume throughout that Clifford gates and Pauli measurements are ideal, so that the only errors are those of the input magic states. A $Z$-type error on $n$ qudits is $Z^{j_1}\otimes\cdots\otimes Z^{j_n}$, and we describe it by the vector $j \in \F_p^{\,n}$. Twirling makes any noise on the magic states diagonal, so that every error is a power of $Z$. It does not in general make the nonzero powers equally likely, and the standard model adds this as a further assumption. When $p - 1$ is a multiple of 3, part of this assumption can be enforced. The Clifford gates $|x\rangle \to |sx\rangle$ with $s^3 = 1$ leave the magic state unchanged and map $Z^j$ to $Z^{j/s}$, so twirling over them makes the error uniform on each coset of the cube roots of unity. At $p = 7$ the two cosets, $\{1,2,4\}$ and $\{3,5,6\}$, are exchanged by $j \to -j$, so any noise that is symmetric under $Z \to Z^{-1}$ becomes exactly uniform. In this model each input independently suffers $Z^{j_l}$ with $j_l \neq 0$ with probability $\epsilon$, and the nonzero value of $j_l$ is uniform \cite{prakash2026a}. We use this model throughout, and in Sec.~\ref{sec:bias} we test how much the results depend on it.

A distillation code is specified by two matrices over $\F_p$, namely the stabilizer rows $G_0$ with row space $A$ and the $k$ logical rows $H_1$, one for each output. Both come from a triorthogonal space. Following \cite{campbell2012,saha2025}, a space $C \subseteq \F_p^{\,N}$ with basis rows $b_1,\dots,b_K$ is triorthogonal if all pairwise and all triple coordinatewise products of the rows, repeated rows included, sum to zero modulo $p$ \cite{nezami2022,wills2026,rengaswamy2020},
\begin{equation}
\sum_{l=1}^{N} b_{a,l}\,b_{b,l} = 0, \qquad \sum_{l=1}^{N} b_{a,l}\,b_{b,l}\,b_{c,l} = 0 \qquad \text{for all } a,b,c.
\end{equation}
For $p \ge 5$ the triple condition alone already gives a transversal diagonal gate \cite{prakash2026a,prakash2026c}, although such conditions do not by themselves make the logical gate non-Clifford \cite{guzmanvega2026}. All our codes satisfy both conditions. At $p = 3$ the gate $U$ has order 9, but the same triple condition modulo 3 suffices, and the transversal gate then acts as $U$ on each output up to a Pauli correction \cite{prakash2026a}. Puncturing $k$ linearly independent columns of such a space gives $H_1$ from the punctured columns and $G_0$ from the rows that vanish there. The transversal diagonal gate then acts as a logical non-Clifford gate on the $k$ outputs \cite{saha2025}. We say that such a code has a diagonal logical form: the transversal gate acts as $U$ on each output separately, so that a round returns $k$ copies of the magic state. For some codes with $k > 1$, such as unpunctured Reed--Solomon codes, the transversal gate instead couples the outputs \cite{prakash2026c}, and these codes do not distill $k$ copies of $\ket{U}$.

Our codes come from the Reed--Muller codes $\RM(r,m)$, whose rows are the polynomials of degree at most $r$ in $m$ variables, evaluated at the $p^m$ points of $\F_p^{\,m}$. Since $\sum_{x\in\F_p} x^e$ vanishes unless $e$ is a positive multiple of $p-1$, a polynomial of degree below $m(p-1)$ sums to zero over $\F_p^{\,m}$, and $\RM(r,m)$ is thus triorthogonal when $3r < m(p-1)$ \cite{lidl1997}. We write $r_{\max}$ for the largest such $r$, and $\RM_p(r,m)$ when the prime needs to be shown. Puncturing $k$ points then gives a $\code{p^m-k}{k}{d}{p}$ code whose outputs are the punctured points, and the choice of those points is the search problem \cite{saha2025}. By an unweighted evaluation code we mean a code obtained in this way by puncturing and shortening a Reed--Muller code, or more generally any code whose columns are a subset of $\F_p^{\,m}$, each column carrying the gate $U$ itself. After this section, ``punctured Reed--Muller codes'' refers to this class.

With the code and the noise model fixed, we now describe the outcome of a round. Let $j$ be the error on its inputs, and recall that $G_0$ holds the stabilizer rows and $H_1$ the logical rows. The round accepts if every syndrome vanishes, $G_0 j = 0$, and output $i$ is wrong if, in addition, $(H_1 j)_i \neq 0$. The acceptance probability $\Pacc(\epsilon)$ multiplies the cost. Two output errors matter. A following round consumes the error per output,
\begin{equation}
\eout(\epsilon) = \frac{1}{k}\sum_{i=1}^{k} \Pr\big[(H_1 j)_i \neq 0 \,\big|\, \text{accept}\big].
\end{equation}
Tables usually quote the block error instead, which is the probability that at least one output is wrong. At small $\epsilon$ we have $\eout \approx c\,\epsilon^d$ with $c = L_d/(p-1)^d$. Here $L_d$ is the number of weight-$d$ vectors $j$ with $G_0 j = 0$ and $(H_1 j)_i \neq 0$, averaged over the outputs $i$. We write $A_d$ for the number of weight-$d$ vectors with $G_0 j = 0$ and $H_1 j \neq 0$, so that $L_d \ge A_d/k$. The threshold $\epsilon^*$ is the smallest positive root of $\eout(\epsilon) = \epsilon$. Since the noise model and the acceptance rule are unchanged when $j$ is multiplied by a nonzero scalar, the error on each output is again uniform over the nonzero powers. Thus the same model applies to every round of a protocol. The $k$ outputs of a block do not in general have equal error rates, so we assign the outputs to the inputs of the next round at random, which gives every input the average $\eout$.

We measure the cost of a protocol by the expected number of raw magic states per output,
\begin{equation}
\Nraw = \prod_i \frac{n_i}{k_i\,P_{\mathrm{acc},i}} ,
\label{eq:nraw}
\end{equation}
where the product runs over the rounds of the protocol. We write $\epsilon_0 \to \delta$ for a protocol that takes raw states of error $\epsilon_0$ to outputs of error at most $\delta$. A reduction of $x\times$ means that $\Nraw$ of the best protocol that may use the new code is $x$ times smaller than that of the best protocol built from the known codes at the same prime.

\section{New codes}
\label{sec:codes}
The distance of a distillation code is the smallest weight of a vector $j$ with $G_0 j = 0$ and $H_1 j \neq 0$, that is, of an accepted error that acts nontrivially on at least one output. We call such vectors logical operators. This is the distance against $Z$ errors. No other distance is needed, since in the model of Sec.~\ref{sec:background} every error on the input magic states is a power of $Z$. It is also the distance of the stabilizer code. By the pairwise condition, every $X$-type logical operator gives such a vector with the same support, after each entry is multiplied by the exponent of its qudit (Sec.~\ref{sec:weighted}). Unless stated otherwise, we prove the distances below in two steps. An exhaustive meet-in-the-middle (\textsc{MitM}) search finds no dependent set of columns of $G_0$ of size up to $d-1$, and an explicit logical operator of weight $d$ shows that the bound is reached \cite{dumer1996}.

\subsection{Exponent-weighted Reed--Muller codes}
\label{sec:weighted}
At $r = r_{\max}$, the largest degree for which $\RM(r,m)$ is triorthogonal, unweighted punctured Reed--Muller codes cannot use a proper subset of the affine grid, as Lemma~\ref{lem:grid} below shows, and exponent-weighted codes are our way around this limit. In these codes qudit $x$ receives the gate $U^{g(x)}$ instead of $U$, where $g$ is a polynomial on $\F_p^{\,m}$. We call $g(x)$ the exponent of qudit $x$, and the code is supported on $X = \{x : g(x) \neq 0\}$. The idea of weighting the columns of a generator matrix appears in \cite{prakash2026a,prakash2026b}. The qudit color codes of \cite{watson2015a} already apply $U$ on one half of a bipartite lattice and $U^{-1}$ on the other. These codes are not the weighted Reed--Muller codes of \cite{sorensen1992}, which change the degree of the polynomials and not the gate on each qudit, so we call ours exponent-weighted. The condition on $g$ that we use is the~following.

\begin{lemma}[Triorthogonality with exponents]
\label{lem:weighted}
Let $g$ be a polynomial on $\F_p^{\,m}$ of degree at most $m(p-1)-1-3r$. Then for all $f_1, f_2, f_3 \in \RM(r,m)$,
\begin{equation}
\begin{aligned}
\sum_{x \in X} g(x)\, f_1(x) f_2(x) &= 0 ,\\
\sum_{x \in X} g(x)\, f_1(x) f_2(x) f_3(x) &= 0 ,
\end{aligned}
\end{equation}
so $\RM(r,m)$ on $X$ is triorthogonal with weights $g(x)$.
\end{lemma}
\begin{proof}
The product $g f_1 f_2 f_3$ has degree at most $m(p-1)-1 < m(p-1)$, so its sum over $\F_p^{\,m}$ vanishes, and the points outside $X$ contribute nothing because $g$ vanishes there, and the same holds for $g f_1 f_2$.
\end{proof}

The condition is also necessary. The products $f_1 f_2 f_3$ span $\RM(3r,m)$, whose dual is $\RM(m(p-1)-1-3r,m)$ \cite{delsarte1970,assmus1992}, so a weight function that satisfies the triple condition is a polynomial of at most this degree. For an unweighted code the weight function is the indicator function of its set of columns, which gives the following.

\begin{lemma}[No proper triorthogonal subsets of the grid]
\label{lem:grid}
A subset $S \subseteq \F_p^{\,m}$ of columns of $\RM(r,m)$ gives a triorthogonal code if and only if its indicator function $1_S$ lies in $\RM(t,m)$, with $t = m(p-1) - 3r - 1$. If $2t < p$, then $S$ is empty or the whole grid.
\end{lemma}
\begin{proof}
By Lemma~\ref{lem:weighted} and the argument above, the conditions hold exactly when $1_S \in \RM(t,m)$. On each affine line, $1_S$ is then a polynomial $h$ of degree at most $t$ with values in $\{0,1\}$. Since $h(h-1)$ has degree $2t < p$ and vanishes at all $p$ points of the line, it is the zero polynomial, so $h$ is constant on every line. Thus $1_S$ is constant.
\end{proof}

The condition $2t < p$ holds at the largest allowed $r$ for every $p \ge 5$, and at $p = 3$ for $m = 5$ but not for $m = 6$. In these cases the only triorthogonal set of columns inside the affine grid is the whole grid, so every unweighted evaluation code is a punctured Reed--Muller code.

The exponents bring a cost that unweighted codes do not have. The output qudits must carry gates that are equivalent to $U$ under Clifford operations. Conjugating $U$ by the Clifford gate $|x\rangle \to |sx\rangle$ gives $U^{s^3}$, so $U^a$ is equivalent to $U$ exactly when $a$ is a nonzero cube modulo $p$ \cite{cui2017,desilva2021}. At $p = 7$ the cubes are $\{1, 6\}$, so the outputs must be qudits whose exponent lies in $\{1,6\}$, which we call the output class, while the other qudits are not restricted.

However, since $U^a$ and $U^b$ are equivalent only if $a/b = \pm 1$ at $p = 7$, a code whose exponents take all six nonzero values consumes raw magic states of three inequivalent types, $\ket{U}$, $\ket{U^2}$ and $\ket{U^3}$. If only raw $\ket{U}$ is available, the other two types must be made from it.

\subsection{Sphere codes at \texorpdfstring{$p = 7$}{p = 7}}
At $p = 7$, $m = 4$ and $r = 7$, the largest allowed degree of $g$ is 2. We take the sphere $g = x_1^2+x_2^2+x_3^2+x_4^2$, whose support has 2016 points, on which $\RM(7,4)$ has rank 326. We puncture $k$ random points of the output class, which has 672 points. For comparison, the earlier $k = 1$ codes at $p = 7$ have $\gamma$ between 1.77 and 3.3 \cite{saha2025,prakash2026a,prakash2026b}. Table~\ref{tab:p7} lists the sphere codes. Their distance proofs rest on a lemma about the output class.

\begin{table}[t]
\centering
\caption{Sphere codes at $p = 7$, $m = 4$, $r = 7$. The two codes with $n = 1746$ and $k = 270$ have different output sets, which shows how strongly $d$ depends on the choice of outputs. $\epsilon^*_{\mathrm{lb}}$ is a lower bound on the threshold.}
\label{tab:p7}
\begin{ruledtabular}
\begin{tabular}{l|cc}
code & $\gamma$ & $\epsilon^*_{\mathrm{lb}}$ \\
\colrule
$\code{1745}{271}{7}{7}$ & 0.957 & $0.370\%$ \\
$\code{1746}{270}{7}{7}$ & 0.959 & $0.370\%$ \\
$\code{1751}{265}{7}{7}$ & 0.970 & $0.369\%$ \\
$\code{1756}{260}{7}{7}$ & 0.982 & $0.368\%$ \\
$\code{1746}{270}{6}{7}$ & 1.042 & $0.250\%$ \\
\end{tabular}
\end{ruledtabular}
\end{table}

\begin{lemma}[Output-class block]
\label{lem:block}
For the sphere exponent at $p = 7$, $m = 4$, $r = 7$, the 35 polynomials $(g-1)(g-6)\,h$ with $h \in \RM(3,4)$ lie in $\RM(7,4)$ and vanish on every output-class qudit. Thus $\RM(7,4)$ has rank at most $291$ on the output class.
\end{lemma}
\begin{proof}
The output-class qudits are the points where $g \in \{1,6\}$, so $(g-1)(g-6)$ vanishes there. Since $(g-1)(g-6)$ has degree 4 and $h$ has degree at most 3, the product has degree at most 7. The 35 products are linearly independent on $X$, which we checked directly, so the rank on the output class is at most $326-35 = 291$.
\end{proof}

Lemma~\ref{lem:block} has three consequences. First, the rank 291 bounds $k$. Second, the $672-k$ output-class qudits that are not outputs see only $291-k$ independent checks, and the low-weight logical operators are found among them. Third, the 35 polynomials $(g-1)(g-6)\,h$ are checks of the code, and a logical operator is orthogonal to every check. Since these checks vanish on the output class, the part of a logical operator outside the output class, multiplied by $(g-1)(g-6)$, is orthogonal to $\RM(3,4)$. It is thus a word of the dual code $\RM(20,4)$, whose minimum distance is 5 \cite{kasami1968,delsarte1970}. The second point makes the search fast, since a \textsc{MitM} search on at most 412 output-class columns replaces a search on 1756 columns, and the third point makes it complete.

The words of $\RM(20,4)$ of low weight are known. Those of weight at most 7 lie on an affine line (see also \cite{rolland2010,leducq2013,ballet2014}), and those of weight 8 and 9 lie in a plane, as shown in Appendix~\ref{app:rm20}. For the $d = 7$ codes of Table~\ref{tab:p7}, logical operators of weight below 7 are thus excluded by exhaustive searches and by a test of the words on lines outside the output class, and a logical operator of weight 7 is exhibited. The steps are given in Appendix~\ref{app:rm20}.

The same argument gives all weight-7 logical operators of $\code{1746}{270}{7}{7}$, which has more outputs and thus a smaller $n/k$. They fall into 46 classes of six scalar multiples. Unlike the 24 weight-7 logical operators of $\code{1756}{260}{7}{7}$, which act on few outputs, these act on most of the 270 outputs, with $L_7 = 193$ per output.

The number of outputs is limited by the checks on the output class. Logical operators of low weight on the output-class columns are of two kinds. Some lie in a single plane of $\F_7^{\,4}$. We remove these with a test on planes. For each plane we find the lowest weight of a vector of $\ker G_0$ supported on the output-class columns of that plane, and we reject the draw if this weight is 6 or less in any plane. The other logical operators are not confined to a plane, and for these we use a random model. With $n_c = 672 - k$ output-class columns that are not outputs and $291 - k$ checks, a random choice of outputs has on average
\begin{equation}
E[N_w] \approx \binom{n_c}{w} \frac{(p-1)^{w-1}}{p^{\,291-k}}
\label{eq:window}
\end{equation}
words of weight $w$ on these columns, counted up to scalar multiples, and a weight-6 word gives $d = 6$. Table~\ref{tab:window} lists the prediction for $k$ from 269 to 273, where we take the number of such words to be Poisson distributed, so that a fraction $e^{-E[N_6]}$ of the draws has none. Among draws that pass the test on planes, this fraction falls from 0.92 at $k = 270$ to 0.02 at $k = 272$. We determined the distance of every draw that passes the test, and the last column of the table gives the fraction with $d = 7$. In six of the 14 draws with $d = 6$ at $k \le 271$, the logical operator of weight 6 lies on four parallel lines of the output class, a kind of word that the random model does not count. The best is $\code{1745}{271}{7}{7}$, with $\gamma = 0.957$.

Equation~\eqref{eq:window} also agrees, within statistical errors, with exact counts of weight-6 words on a small block of columns of the unweighted $\RM_{11}(13,4)$ punctured at random points. Thus $k = 271$ is the largest value at which we found $d = 7$, and the model predicts that larger values are rare for the sphere construction at $m = 4$.

\begin{table}[t]
\centering
\caption{The sphere codes at the largest values of $k$. Expected numbers of weight-5 and weight-6 words on the output-class columns from Eq.~\eqref{eq:window}, the predicted fraction $e^{-E[N_6]}$ of draws with no weight-6 word, and the measured fraction with $d = 7$ among the draws that pass the test on planes.}
\label{tab:window}
\begin{ruledtabular}
\begin{tabular}{c|ccccc}
$k$ & checks & $E[N_5]$ & $E[N_6]$ & $P(N_6 = 0)$ & measured \\
\colrule
269 & 22 & $3\times10^{-5}$ & 0.011 & 0.99 & 21/22 \\
270 & 21 & $2\times10^{-4}$ & 0.079 & 0.92 & 42/51 \\
271 & 20 & $1.4\times10^{-3}$ & 0.54 & 0.58 & 9/13 \\
272 & 19 & 0.0095 & 3.7 & 0.02 & 0/11 \\
273 & 18 & 0.07 & 26 & $6\times10^{-12}$ & 0/17 \\
\end{tabular}
\end{ruledtabular}
\end{table}

\subsection{Paired-cap codes at \texorpdfstring{$p = 7$}{p = 7}}
\label{sec:paired}
A code that needs three types of raw state is at a disadvantage when only $\ket{U}$ is available, so we looked for exponent-weighted codes in which every exponent is $\pm 1$. At $m = 4$ and $r = 7$ no weighted code with exponents $\pm 1$ exists. The largest allowed degree of $g$ is 2, and on any affine line $g$ is a polynomial of degree at most 2 in one variable. A nonconstant polynomial of degree at most 2 over $\F_7$ takes at least four values, so an exponent with values in $\{0,\pm1\}$ is constant on every line, and thus constant. Such codes at $r = 7$ are then unweighted, and the best one we found is $\code{2093}{308}{5}{7}$, with $\gamma = 1.19$.

At $r = 6$ the largest allowed degree is 5, and
\begin{equation}
g(x) = x_1(x_1-1)(x_1-2)(x_1-3)(x_1-4)
\end{equation}
equals $+1$ on the hyperplane $x_1 = 5$, $-1$ on the hyperplane $x_1 = 6$, and $0$ elsewhere. Two parallel layers with opposite exponents form the double layer of \cite{prakash2026b}, which gives codes with $k = 1$ and leaves $k > 1$ open. Here the layers are hyperplanes of the Reed--Muller grid and the outputs are punctured points, so the code has many outputs. Its support is two parallel hyperplanes with 686 points in total, on which $\RM(6,4)$ has rank 140. Since $U$ and $U^{-1}$ are Clifford-equivalent, these codes need only one type of raw state. On the two hyperplanes, $\RM(6,4)$ restricts to the code $\{(a, a+b) : a \in \RM(6,3),\ b \in \RM(5,3)\}$, with $a$ on $x_1 = 5$ and $a+b$ on $x_1 = 6$ \cite{plotkin1960,sloane1970}.

\begin{figure}[t]
\centering
\includegraphics[width=\columnwidth]{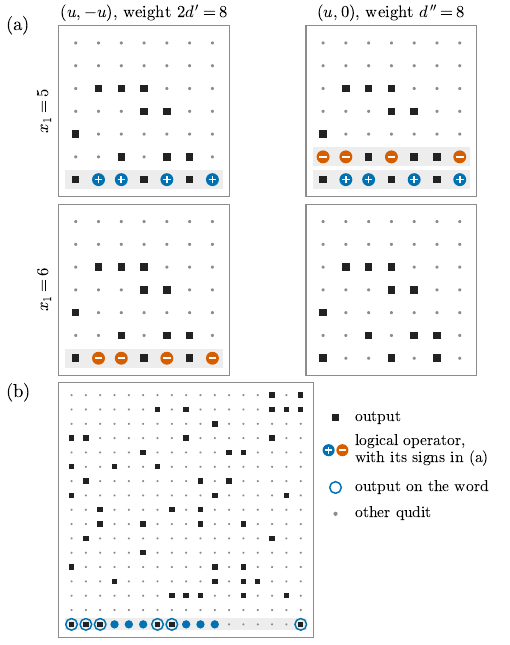}
\caption{Two distances that are set by the outputs on a line. (a) One plane of $\F_7^{\,3}$ for $\code{592}{94}{8}{7}$, shown in the hyperplanes $x_1 = 5$ and $x_1 = 6$, which carry the same outputs. Each shaded line holds three outputs. The four other points of one line, with opposite signs on the two hyperplanes, form a logical operator of weight 8 (left), and so do the four other points of two parallel lines, with opposite signs, on one hyperplane (right). (b) The grid $\F_{17}^{\,2}$ of $\code{237}{52}{6}{17}$, in coordinates in which the line with the most outputs is the bottom row. Twelve points of this line carry a word of the dual code, and the six that are not outputs form a logical operator of weight~6.}
\label{fig:geometry}
\end{figure}

We place the outputs over the same set $Y \subset \F_7^{\,3}$ in both hyperplanes, $S = Y \times \{5,6\}$, so that $k = 2|Y|$ and $n = 686 - 2|Y|$, with $Y$ chosen so that the outputs are independent for both $\RM(6,3)$ and $\RM(5,3)$. Since $\RM(12,3)$ and $\RM(11,3)$ are the duals of $\RM(5,3)$ and $\RM(6,3)$, a logical operator is the part off $S$ of a pair $(u,v)$ with $u, v \in \RM(12,3)$ and $u+v \in \RM(11,3)$. Its weight is $|u \setminus Y| + |v \setminus Y|$, where $|u \setminus Y|$ is the number of points off $Y$ at which $u$ is nonzero. This gives
\begin{equation}
d = \min\big(2d'(Y),\, d''(Y)\big),
\end{equation}
where $d'$ and $d''$ are the smallest numbers of points off $Y$ over nonzero words of $\RM(12,3)$ and of $\RM(11,3)$. If $u$ and $v$ are both nonzero the weight is at least $2d'$, and if one of them is zero it is at least $d''$. Equality holds because $(u,-u)$ with $u$ a word that reaches $d'$, and $(u,0)$ with $u$ a word that reaches $d''$, are both allowed. Figure~\ref{fig:geometry}(a) shows an example of each. Both vectors act on the outputs, because these words cannot vanish on $Y$. The minimum weights of $\RM(12,3)$ and $\RM(11,3)$ are 7 and 14 \cite{kasami1968,delsarte1970}, while $d' \le 5$ (see below), and the second vector matters only if $d'' \le 2d' \le 10$. Thus $d$ is fixed by two distances of codes on $\F_7^{\,3}$ with at most 303 columns, and the proof is much shorter than on the full code.

The lines of $\F_7^{\,3}$ limit $d'$. The 7 points of a line form a word of $\RM(12,3)$, and if the line carries $s$ points of $Y$ this word has $7 - s$ points off $Y$. Any two points of $Y$ lie on a line, so $d' \le 5$ and $d \le 10$. Reaching $d = 10$ needs a cap, which is a set with no three points on a line \cite{hirschfeld1985,hirschfeld1998,edel2001}. However, random caps stop at about 23 points, far too few for $\gamma < 1$, and large caps, such as the 42 affine points of an elliptic quadric, are dependent for $\RM(5,3)$. We thus aim for $d = 8$, which needs $d' = 4$ and $d'' \ge 8$. In order to have $d' = 4$ we allow three points of $Y$ on a line, which gives $d' \le 4$, but not four, which would give $d' \le 3$. For every set we use, a direct computation confirms $d' = 4$. Thus $Y$ is not a cap. We keep the name paired-cap because $Y$ is used on both hyperplanes and, like a cap, is defined by a limit on collinear points.

At $d = 8$, $\gamma < 1$ needs $|Y| \ge 39$. Sets of this kind grown at random stop at 46 or 47 points, and a greedy search that also swaps one point for two reaches $|Y| = 47$ in every restart. Table~\ref{tab:paired} lists three such codes. For each of them, an exhaustive search proves $d'' \ge 8$, and an exact \textsc{MitM} count gives all weight-8 logical operators, which fix the leading term of $\eout$. For $\code{592}{94}{8}{7}$ these are 2,424 classes with points on both hyperplanes and 578 on one, each with six scalar multiples.

\begin{table}[t]
\centering
\caption{Paired-cap codes at $p = 7$, $m = 4$, $r = 6$. All distances are exact, $A_8$ is an exact count, $L_8$ is the exact average over the outputs, rounded to an integer, and $\epsilon^*_{\mathrm{lb}}$ is a lower bound on the~threshold.}
\label{tab:paired}
\begin{ruledtabular}
\begin{tabular}{l|ccccc}
code & $|Y|$ & $\gamma$ & $A_8$ & $L_8$ & $\epsilon^*_{\mathrm{lb}}$ \\
\colrule
$\code{592}{94}{8}{7}$ & 47 & 0.885 & 18,012 & 9,121 & $1.47\%$ \\
$\code{596}{90}{8}{7}$ & 45 & 0.909 & 6,378 & 599 & $1.46\%$ \\
$\code{606}{80}{8}{7}$ & 40 & 0.974 & 3,360 & 252 & $1.43\%$ \\
\end{tabular}
\end{ruledtabular}
\end{table}

The best of these codes, $\code{592}{94}{8}{7}$, has $L_8$ about 15 times larger than $\code{596}{90}{8}{7}$, because its set $Y$ has many more subsets that reach $d'$. Its block length is about $10^{8}$ times shorter than that of the earlier $\gamma < 1$ code at $p = 7$, which has $n \approx 9.6\times10^{10}$ \cite{saha2025}.

The encoder is also simple. Since the encoded state is a superposition over $\{(a, a+b)\}$, it can be prepared by a fast $\RM(6,3)$ encoder on $x_1 = 5$, a fast $\RM(5,3)$ encoder on $x_1 = 6$, and 343 CSUM gates from the first hyperplane to the second. This takes 6,058 two-qudit gates per round, against 26,559 for the sphere codes prepared on the full grid, and the same circuit serves all three codes, since the outputs only decide which qudits are kept. We simulated the circuit and checked that it prepares the correct state.

\subsection{Punctured Reed--Muller codes at \texorpdfstring{$p \ge 17$}{p ≥ 17}}
\label{sec:m2}
At larger primes, two-dimensional Reed--Muller codes already reach $\gamma < 1$. Unpunctured Reed--Solomon codes such as $\code{17}{6}{3}{17}$ and $\code{19}{7}{3}{19}$ also have $\gamma < 1$ \cite{prakash2026c}, but their logical form is not diagonal, so they do not distill $k$ copies of $\ket{U}$. Table~\ref{tab:m2} lists the punctured codes, which use $r = r_{\max}$. The smallest of them, $\code{237}{52}{6}{17}$, is about 330 times shorter than the $p = 17$ code of \cite{saha2025}. On a line, $\RM(r,2)$ restricts to a Reed--Solomon code of dimension $r+1$, so the words of the dual code on a line have weight at least $r+2$, and every $r+2$ points of the line carry one \cite{delsarte1970}. Such a word loses one unit of weight for each output on its line, so
\begin{equation}
d \le r + 2 - L ,
\label{eq:linebound}
\end{equation}
where $L$ is the largest number of outputs on a line. We call this the line bound, and every code in Table~\ref{tab:m2} reaches it. Figure~\ref{fig:geometry}(b) shows it for $\code{237}{52}{6}{17}$. Spreading the outputs so that $L$ is smaller raises the line bound. However, it does not raise the distance in the draws we tried, where an exhaustive search finds logical operators below the line bound whose supports are not on a line. For $\code{296}{65}{6}{19}$ and the codes at $p \ge 23$ we add random outputs while no line exceeds the value of $L$ in Table~\ref{tab:m2}. At $p \ge 23$ we choose $k$ so that 15 checks remain.

At $p = 31$ we have $L = 14$, so the line bound is 7, and a logical operator of weight 6 would need a support that is not on a line. The code has few enough checks for an exact collision search over all splittings of a candidate support into two triples. The search covers all columns and finds no logical operator of weight 6, so the distance of $\code{766}{195}{7}{31}$ is 7. Exact searches tailored to the structure of a code have also settled the distance of large qubit codes \cite{hu2026}.

\begin{table}[t]
\centering
\caption{Punctured $\RM_p(r_{\max},2)$ codes with $\gamma < 1$. $L$ is the largest number of outputs on a line. In every row a \textsc{MitM} search shows that $d$ equals the line bound of Eq.~\eqref{eq:linebound}.}
\label{tab:m2}
\begin{ruledtabular}
\begin{tabular}{cc|ccc}
$p$ & code & $\gamma$ & $r$ & $L$ \\
\colrule
17 & $\code{237}{52}{6}{17}$ & 0.847 & 10 & 6 \\
19 & $\code{293}{68}{5}{19}$ & 0.908 & 11 & 8 \\
19 & $\code{296}{65}{6}{19}$ & 0.846 & 11 & 7 \\
23 & $\code{424}{105}{6}{23}$ & 0.779 & 14 & 10 \\
29 & $\code{666}{175}{6}{29}$ & 0.746 & 18 & 14 \\
31 & $\code{766}{195}{7}{31}$ & 0.703 & 19 & 14 \\
\end{tabular}
\end{ruledtabular}
\end{table}

\subsection{Small Reed--Muller codes at \texorpdfstring{$p = 3$}{p = 3}, 11 and 13}
\label{sec:negative}
Since $\gamma < 1$ requires $d > n/k$, a small code needs a large distance at a high rate. Bounds on the rate and distance of codes with transversal non-Clifford gates \cite{berardini2024,prakash2026c} and on the inputs of any distillation protocol \cite{baladagaggioli2026b} limit both. For punctured Reed--Muller codes at $p = 3$, 11 and 13 we find no such code with a few hundred qudits.

The reason has two parts. First, by Lemma~\ref{lem:grid}, at the largest allowed $r$ every unweighted evaluation code is a punctured Reed--Muller code, so no other set of columns of the grid is available. Second, the distance of a punctured Reed--Muller code is limited by words supported on low-dimensional flats, as in the line bound of Eq.~\eqref{eq:linebound}. A word of the dual code $\RM(m(p-1)-r-1,m)$ supported on a line or a plane loses one unit of weight for every punctured point on it. At the density of punctured points that $\gamma < 1$ needs, in every case we tried some line or plane carries enough of them to push the distance below $n/k$. At $p = 11$ we drew about 3,900 sets of punctured points for $\RM_{11}(6,2)$, with $k$ between 4 and 30 and few points on a common line. The best code is $\code{100}{21}{4}{11}$, with $\gamma = 1.126$, while $\gamma < 1$ would need $d = 5$. At $p = 13$, about 7,000 draws for $\RM_{13}(7,2)$ with $k$ between 16 and 32 give at best $\code{145}{24}{5}{13}$, with $\gamma = 1.118$. At $p = 3$ we searched $\RM_3(3,5)$ and $\RM_3(3,6)$ with about 4,000 draws from random samplers, samplers that avoid flats, and cap sets. The smallest $\gamma$ remains the 1.239 of the published $\code{206}{37}{4}{3}$ \cite{saha2025}.

Three families that are not Reed--Muller codes do no better. Triorthogonal cyclic codes of length $p^2-1$ at $p = 11$ and 13, which include the Bose--Chaudhuri--Hocquenghem (BCH) codes of sufficient dimension, have distance at most 2 in every random puncture set we tried at the density that $\gamma < 1$ needs. One-point algebraic-geometry codes on the elliptic curves over $\F_7$, $\F_{11}$ and $\F_{13}$ and on the curves $y^2 = f(x)$ of genus 2 over $\F_7$ with $f$ a monic quintic are triorthogonal only when they are Reed--Solomon codes with repeated columns, and Artin--Schreier curves $y^p - y = f(x)$ give no one-point codes over $\F_p$.

This is numerical evidence, and its scope is limited. At $p = 5$ the punctured code $\code{519}{106}{5}{5}$ of \cite{saha2025} has $\gamma < 1$, and at $p = 7$ the unweighted Reed--Muller codes at $m = 4$ with $k$ between 127 and 312 have not been excluded. Exponent-weighted codes avoid Lemma~\ref{lem:grid}, because their columns carry exponents. Our first searches with exponent-weighted codes at $p = 3$, 11 and 13 found none at a size where we can determine the distance.

\subsection{The Reed--Solomon family for \texorpdfstring{$p \ge 23$}{p ≥ 23}}
\label{sec:rs}
At $m = 1$ the quantum code is a punctured maximum distance separable code, so $d = r_{\max} - k + 2$ with $r_{\max} = \lfloor (p-2)/3\rfloor$, whichever points are punctured \cite{macwilliams1977,reed1960,singleton1964}. The whole $\gamma < 1$ family can thus be listed without any search. Since $\gamma < 1$ means $d > n/k$, it holds when $k(r_{\max}+3-k) > p$. The best $k$ gives $\lfloor (r_{\max}+3)^2/4 \rfloor$ on the left, which exceeds $3r_{\max}+4 \ge p$ for $r_{\max} \ge 8$. Thus such a code exists at every prime $p \ge 29$, and at $p = 23$ the example below is one. These codes follow from the constructions of \cite{krishna2019,saha2025}, and we tabulate the best one at each prime. For example, at $p = 23$ the code $\code{18}{5}{4}{23}$ has $\gamma = 0.924$, below the $\gamma = 0.948$ of the code $\code{17}{6}{3}{23}$ listed in \cite{saha2025}. The smallest $\gamma$ at each prime falls to about 0.51 by $p = 97$ (Table~\ref{tab:rs}). The Reed--Solomon codes are the shortest known $\gamma < 1$ codes at each prime $p \ge 23$, but not those with the smallest $\gamma$. At $p = 23$, 29 and 31, for example, the codes of Sec.~\ref{sec:m2} have smaller $\gamma$.

\begin{table*}[t]
\centering
\caption{The Reed--Solomon code with the smallest $\gamma$ at each prime.}
\label{tab:rs}
\begin{ruledtabular}
\begin{tabular}{ccc|c||ccc|c||ccc|c}
$p$ & $r_{\max}$ & code & $\gamma$ & $p$ & $r_{\max}$ & code & $\gamma$ & $p$ & $r_{\max}$ & code & $\gamma$ \\
\colrule
23 & 7 & $\code{18}{5}{4}{23}$ & 0.924 & 43 & 13 & $\code{34}{9}{6}{43}$ & 0.742 & 71 & 23 & $\code{53}{18}{7}{71}$ & 0.555 \\
29 & 9 & $\code{22}{7}{4}{29}$ & 0.826 & 47 & 15 & $\code{36}{11}{6}{47}$ & 0.662 & 73 & 23 & $\code{56}{17}{8}{73}$ & 0.573 \\
31 & 9 & $\code{25}{6}{5}{31}$ & 0.887 & 53 & 17 & $\code{40}{13}{6}{53}$ & 0.627 & 79 & 25 & $\code{60}{19}{8}{79}$ & 0.553 \\
37 & 11 & $\code{29}{8}{5}{37}$ & 0.800 & 59 & 19 & $\code{45}{14}{7}{59}$ & 0.600 & 83 & 27 & $\code{62}{21}{8}{83}$ & 0.521 \\
41 & 13 & $\code{31}{10}{5}{41}$ & 0.703 & 61 & 19 & $\code{47}{14}{7}{61}$ & 0.622 & 89 & 29 & $\code{67}{22}{9}{89}$ & 0.507 \\
 & & & & 67 & 21 & $\code{51}{16}{7}{67}$ & 0.596 & 97 & 31 & $\code{73}{24}{9}{97}$ & 0.506 \\
\end{tabular}
\end{ruledtabular}
\end{table*}

\subsection{Level-set codes for \texorpdfstring{$p \ge 11$}{p ≥ 11}}
\label{sec:levelsets}
A different choice of outputs gives $\gamma < 1$ with a proof that needs no search. Let the outputs $O$ be the full zero set of a polynomial $q$ of degree $\Delta$ on $\F_p^{\,m}$, and puncture $\RM(r,m)$ at $O$, with $3r < m(p-1)$.

\begin{lemma}[Level sets]
\label{lem:levelset}
If the columns of $\RM(r,m)$ at $O$ are independent, the code has $k = |O|$, $n = p^m - k$ and
\begin{equation}
\begin{aligned}
d &\ge d\big(\RM(m(p-1) - r + \Delta - 1, m)\big),\\
k &\le \dim \RM(r,m) - \dim \RM(r-\Delta,m).
\end{aligned}
\end{equation}
\end{lemma}
\begin{proof}
For every $h \in \RM(r-\Delta,m)$ the product $q h$ has degree at most $r$ and vanishes on $O$, so it is a check of the punctured code. A logical operator $e$ on the remaining points thus satisfies
\begin{equation}
\sum_x e_x\, q(x)\, h(x) = 0
\end{equation}
for all such $h$, so $q e$ lies in the dual of $\RM(r-\Delta,m)$, which is $\RM(m(p-1)-r+\Delta-1,m)$. Since $q$ does not vanish off $O$, $q e$ has the same support as $e$, which proves the distance bound. The checks $q h$ span a space of dimension $\dim\RM(r-\Delta,m)$ inside the checks of the code. To see this, note that $3r < m(p-1)$ gives
\begin{equation}
\RM(r-\Delta,m) \subseteq \RM(r,m) \subseteq \RM(r,m)^\perp .
\end{equation}
A nonzero $h$ that vanished at every point off $O$ would thus be a dual word of $\RM(r,m)$ supported inside $O$, that is, a linear relation among the columns at $O$, which the hypothesis excludes. This gives the bound on~$k$.
\end{proof}

The minimum distance of the dual code is $(p-\beta)\,p^{\,m-\alpha-1}$ for $m(p-1)-r+\Delta-1 = \alpha(p-1)+\beta$ \cite{kasami1968,delsarte1970}. At $p = 11$, $m = 4$, $r = 13$ and $\Delta = 3$ the dual code is $\RM(29,4)$, with distance 22, and the bound on $k$ is 1319. A random cubic whose zero set has independent columns gives $\code{13332}{1309}{22}{11}$, and an explicit logical operator of weight 22 shows that $d = 22$ exactly.

At $p = 13$ cubic zero sets exceed the bound of 1996, and a quartic gives $\code{26287}{2274}{d}{13}$, which is about 2,300 times shorter than the earlier $\gamma < 1$ code at $p = 13$ \cite{saha2025}. Lemma~\ref{lem:levelset} gives only $d \ge 13$ here, since it uses only the checks $q h$. The other checks raise the bound. For a logical operator $e$ of weight below 25, the word $q e$ of the dual code is supported on one or two lines \cite{delsarte1970,leducq2012,rolland2010,leducq2013}. We tested every word of this kind that vanishes on $O$ against 24 checks of the code, and none passes all of them. Thus $25 \le d \le 33$. At $p = 19$ the words of weight below 72 are supported on three parallel lines of a plane, and the same test raises the bound from 57 to 72.

Table~\ref{tab:levelsets} lists the family. It reaches $\gamma < 1$ at $p = 11$ and 13, although with $n > 10^4$. These codes have the smallest $\gamma$ we know at each of these primes below $n \approx 10^6$. If zero sets with independent columns and about $p^3$ points exist at every prime, as they do in every row of the table, the ratio $n/k$ approaches $p$ and the bound on $d$ grows as about $p^2/3$, so the bound on $\gamma$ approaches~$1/2$.

\begin{table}[t]
\centering
\caption{Level-set codes at $m = 4$ and $r = r_{\max}$, with various $\Delta$. Lower bounds on $d$ follow from Lemma~\ref{lem:levelset}. At $p = 13$ and 19 the lower bounds use the further checks described in the text, and the upper bounds come from explicit logical operators. The threshold bounds $\epsilon^*_{\mathrm{lb}}$ use the Singleton bound at every weight and the lower bound on $d$.}
\label{tab:levelsets}
\begin{ruledtabular}
\begin{tabular}{ccc|cc}
$p$ & $\Delta$ & code & $\gamma$ & $\epsilon^*_{\mathrm{lb}}$ \\
\colrule
11 & 3 & $\code{13332}{1309}{22}{11}$ & 0.751 & $0.303\%$ \\
13 & 4 & $\code{26287}{2274}{25\text{--}33}{13}$ & $\le 0.761$ & $0.194\%$ \\
17 & 3 & $\code{78455}{5066}{68}{17}$ & 0.649 & $0.220\%$ \\
19 & 4 & $\code{123284}{7037}{72\text{--}96}{19}$ & $\le 0.670$ & $0.155\%$ \\
23 & 3 & $\code{267467}{12374}{138}{23}$ & 0.624 & $0.151\%$ \\
29 & 3 & $\code{682660}{24621}{232}{29}$ & 0.610 & $0.108\%$ \\
31 & 3 & $\code{893420}{30101}{248}{31}$ & 0.615 & $0.091\%$ \\
\end{tabular}
\end{ruledtabular}
\end{table}

\section{Output error and cost}
\label{sec:engine}
\subsection{Exact curves}
The probability that a random error lies in the dual of a code $C$ follows from the MacWilliams identity \cite{macwilliams1977,macwilliams1963},
\begin{equation}
\Pr[j\in C^\perp] = |C|^{-1}\sum_{c\in C}(1-\eta)^{\mathrm{wt}(c)}, \qquad \eta = \frac{p\,\epsilon}{p-1}.
\label{eq:macw}
\end{equation}
Thus acceptance and failure need only the weight enumerators of the small space $A$, the row space of $G_0$, and of the cosets $A + h_i$, where $h_i$ is row $i$ of $H_1$. We combine these integer counts into one polynomial before evaluating it, which avoids numerical cancellation and gives $\Pacc$, $\eout$ and $\epsilon^*$ to any precision. This computation reproduces Table 2 of \cite{prakash2026a} for all eleven codes we can build.

\begin{figure}[t]
\centering
\includegraphics[width=\columnwidth]{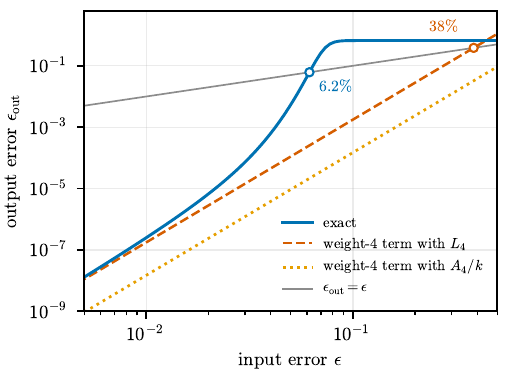}
\caption{Output error per output of $\code{206}{37}{4}{3}$ against the input error. The dashed line keeps only the weight-4 term, $L_4\,\epsilon^4/(p-1)^4$, and the dotted line replaces $L_4$ by $A_4/k$. The thresholds are the crossings with the line $\eout = \epsilon$.}
\label{fig:leading}
\end{figure}

The exact curves show that $A_d/k$ underestimates the error per output, increasingly so as $k$ grows, because the logical rows are dense and one low-weight error corrupts many outputs at once. For the codes with $k \le 28$ that we enumerate, $L_d$ is 2 to 6 times $A_d/k$. On $\code{519}{106}{5}{5}$, where we average over 16 of the 106 outputs, it is about 85 times, since a typical weight-5 error corrupts most of the outputs. The leading-order threshold, the solution of $c\,\epsilon^d = \epsilon$, fails as well. It is $38\%$ for $\code{206}{37}{4}{3}$, against the exact $6.2\%$ (Fig.~\ref{fig:leading}), and $90\%$ for $\code{519}{106}{5}{5}$, against $4.3\%$ from the exact curves of these outputs.

\subsection{Lowering \texorpdfstring{$A_d$}{Ad} at fixed parameters}
\label{sec:lowAd}
For qutrits our search finds $\code{689}{40}{5}{3}$ with $\gamma = 1.769$, below the published $\code{690}{39}{5}{3}$ at $1.785$ at the same distance \cite{saha2025}. The search can also lower the number $A_d$ of weight-$d$ logical operators at fixed $[[n,k,d]]$, as Table~\ref{tab:lowAd} shows. These drops in $A_d$ improve the leading coefficient $c$ of $\eout \approx c\,\epsilon^d$. The gain in $c$ differs from the ratio of the $A_d$ values, because $c$ is set by $L_d$, which also depends on how many outputs each logical operator corrupts. However, they leave $\epsilon^*$ unchanged to three or four digits, because the threshold is set by the logical operators of higher weight. None of these codes has $\gamma < 1$ at $p = 3$.

\begin{table}[t]
\centering
\caption{Number $A_d$ of weight-$d$ logical operators for the published code and for our code with the same $[[n,k,d]]$. The two differ only in the choice of punctured points. The last column gives the gain in the leading coefficient $c$ of $\eout$.}
\label{tab:lowAd}
\begin{ruledtabular}
\begin{tabular}{l|ccc}
parameters & $A_d$, code of \cite{saha2025} & $A_d$, our code & gain in $c$ \\
\colrule
$\code{215}{28}{5}{3}$ & 1104 & 720 & $1.64\times$ \\
$\code{206}{37}{4}{3}$ & 880 & 572 & $1.16\times$ \\
$\code{519}{106}{5}{5}$ & 2180 & 1904 & $1.09\times$ \\
\end{tabular}
\end{ruledtabular}
\end{table}

\subsection{Bounds for large codes}
\label{sec:bounds}
For the large codes, $p^{\dim A}$ is too large to enumerate, and we thus bound $\eout$ from above and below. Given all logical operators of weight $d$ and the distance, the weight-$d$ term is exact. Without such a list, the number of weight-$d$ logical operators is bounded by the Singleton bound on the subcode supported on any $w$ points, which allows at most $\binom{n}{w}\,p^{\,w-d+1}$ vectors of weight $w$, here at $w = d$ \cite{singleton1964}. This bound needs the smallest weight of all vectors of $\ker G_0$, not only of the logical operators, and our distance proofs give it, since they exclude every vector of $\ker G_0$ of weight below~$d$. For the sphere codes, it is bounded instead by $6\binom{n_c}{7}$ words inside the $n_c$ output-class columns plus the words on lines of Lemma~\ref{lem:rm20}.

For the upper bound, every accepted error of weight above $d$ is counted as a failure. Their number is bounded in the same way at each weight, or by the sharper bounds at the next two weights that the structure of Sec.~\ref{sec:codes} provides. $\Pacc$ is bounded in the same way. Protocols optimized with this upper bound reach their target. All costs, reductions and threshold bounds that we quote for the large codes use it, unless we call them estimates. They are rounded to the digits shown, and threshold bounds are rounded down. The threshold bound $\epsilon^*_{\mathrm{lb}}$ is the first crossing of the upper bound with $\epsilon$, which is unique because the bound divided by $\epsilon$ increases with $\epsilon$.

For the paired-cap codes the bounds can be written out. The weight-8 logical operators are all known, and for weights 9 and 10 we bound their number using the structure of Sec.~\ref{sec:paired}. An operator supported on one hyperplane lies in a subcode of distance at least 8 on its $w$ points. Since the Griesmer bound \cite{griesmer1960} excludes $[9,2,8]_7$ and $[10,3,8]_7$ codes, that subcode has dimension at most 1 at $w = 9$ and at most 2 at $w = 10$. An operator on both hyperplanes has at least 4 points on each. For a fixed part on one hyperplane, two completions on the other differ by a word with at least 8 points off $Y$, by the definition of $d''$. Two completions of weight $y$ thus cannot agree, in position and in coefficient, on $y-3$ of their points, since they would then differ on at most six. This allows at most $P_y = \lfloor 6^{y-3}\binom{N}{y-3}/\binom{y}{y-3}\rfloor$ completions of weight $y$, where $N = 343 - |Y|$ is the number of qudits on a hyperplane. Let $a_4$ be the number of weight-4 vectors that reach $d'$. The numbers of logical operators of weight 9 and 10 are then at most
\begin{equation}
\begin{aligned}
B_9 &= 12\binom{N}{9} + 2a_4 P_5 ,\\
B_{10} &= 96\binom{N}{10} + 2a_4 P_6 + 48\binom{N}{5} P_5 ,
\end{aligned}
\end{equation}
where the first terms count the operators on one hyperplane and $48\binom{N}{5}$ bounds the parts of weight 5. With $z = \epsilon/[6(1-\epsilon)]$ the upper bound is
\begin{equation}
\eout \le L_8 z^8 + B_9 z^9 + B_{10} z^{10} + 7^{-7}\sum_{w=11}^{n}\binom{n}{w}(7z)^w .
\end{equation}

For $\code{1746}{270}{7}{7}$ and $\code{1756}{260}{7}{7}$, whose weight-7 logical operators are all known, the bounds at weights 8 and 9 raise the threshold bounds to the values in Table~\ref{tab:p7}. For $\code{1745}{271}{7}{7}$, without a list of its weight-7 logical operators, the bounds still prove the threshold bound given in the table. For the paired-cap code $\code{592}{94}{8}{7}$ the threshold bound is about four times the bound for the sphere codes.

\subsection{Protocols and cost}
\label{sec:protocols}
We evaluate $\Nraw$ for protocols in which the inputs of each block come from different blocks of the previous round and share no block of any earlier round. Unless stated otherwise, the cost counts raw magic states only and not Clifford gates. In order to use a code with a low threshold and a high rate, one first needs a round of a small code with a high threshold \cite{prakash2020,zurel2026,jones2013}. For example, at $p = 5$ the protocol $\code{4}{1}{2}{5}\to\code{519}{106}{5}{5}$ reaches $10^{-15}$ from $10^{-2}$ with $\Nraw = 22$, against 267 for recursion of the smallest code.

Table~\ref{tab:savings} compares the large $p = 7$ codes with the best protocol built from known $p = 7$ codes, namely the Reed--Solomon, Reed--Muller, cyclic and doubled codes of \cite{saha2025,prakash2026a,prakash2026b}. This library has seven codes, all with $k = 1$ and $n \le 49$. It does not include the $\gamma < 1$ code of \cite{saha2025}, which is far too long for a factory. The search allows up to five rounds, and the baseline is the cheapest of all such sequences, which an exhaustive search confirms. Table~\ref{tab:protocols} lists, for each pair of input error and target, the cheapest protocol with the known codes and the cheapest one that may use $\code{592}{94}{8}{7}$. Most of each reduction comes from the last round, where the known codes spend 7 to 28 inputs on their one output and the paired-cap code spends 6.3 inputs per output. These costs are averages over many outputs. For example, one block of $\code{592}{94}{8}{7}$ after a round of $\code{7}{1}{3}{7}$ needs 592 accepted first-round blocks and returns 94 outputs~together.

The sphere codes consume raw states of three types, $\ket{U}$, $\ket{U^2}$ and $\ket{U^3}$. Unless we say otherwise, the costs we quote for them assume that all three types are available at the same error rate and the same cost. Under this assumption $\code{1746}{270}{7}{7}$ lowers $\Nraw$ against the known codes by the factors in Table~\ref{tab:savings}. These reductions equal the leading-order estimate, which keeps only the weight-$d$ term of $\eout$, at every $(\epsilon_0, \text{target})$ pair in the table. For $\code{1745}{271}{7}{7}$, without a list of its weight-7 logical operators, the bounds of Sec.~\ref{sec:bounds} still prove reductions of $4.34\times$ at $10^{-2}\to10^{-30}$ and $3.11\times$ at $10^{-3}\to10^{-30}$. Since our bound on higher-weight errors improves with distance, the reductions are largest for the $d = 7$ codes. For $\code{2093}{308}{5}{7}$ and the $d = 6$ sphere code $\code{1746}{270}{6}{7}$, the reductions at $10^{-2}\to10^{-30}$ are only about $1.3\times$, because after a first round the upper bound on their $\eout$ misses this target. From $\epsilon_0 = 10^{-3}$ they are about $3\times$.

If only raw $\ket{U}$ is available, $\ket{U^2}$ and $\ket{U^3}$ are made by teleporting one $\ket{U}$ onto another, at a cost of 2 and 3 raw $\ket{U}$ states. One round of $\code{1746}{270}{7}{7}$ then costs 3762 raw $\ket{U}$ states. The $Z$ errors of the two states add. If the two states have errors $e_1$ and $e_2$, the converted state thus has error $e_1 + e_2 - 7e_1e_2/6$, and the reductions we quote for raw $\ket{U}$ include this. A round is run at the largest error among its inputs. Inputs with a smaller error can be brought to this value by random powers of $Z$, so the curves for equal inputs apply. The reductions then drop to those in the second column of Table~\ref{tab:savings}. This is a constant factor and not a change of the exponent, since only the raw states are converted. In the later rounds of a recursion, $\ket{U^2}$ and $\ket{U^3}$ are distilled directly by the code with every exponent multiplied by 2 or 3, which consumes the same three types. Thus $\gamma$ stays $0.959$.

The paired-cap code $\code{592}{94}{8}{7}$ has the largest $L_8$ of the codes in Table~\ref{tab:paired}. However, its higher rate outweighs this, and it gives the lowest cost at every pair of input error and target in Table~\ref{tab:savings}. The paired-cap codes are also the first $p = 7$ codes we know of that have a smaller $\Nraw$ than the known codes at $10^{-3}\to10^{-15}$. Since $\code{592}{94}{8}{7}$ needs only raw $\ket{U}$, these numbers do not depend on the assumption of equal cost for three types. Against the protocol built from known codes with raw $\ket{U}$ only, its $\Nraw$ is $4.60$ times smaller at $10^{-3}\to10^{-30}$, more than twice the factor of $\code{1746}{270}{7}{7}$ under the same condition. Before the paired caps, the best code with raw $\ket{U}$ only was the unweighted $\code{2093}{308}{5}{7}$, with $3.65\times$ at $10^{-3}\to10^{-30}$.

\begin{figure*}[t]
\centering
\includegraphics[width=\textwidth]{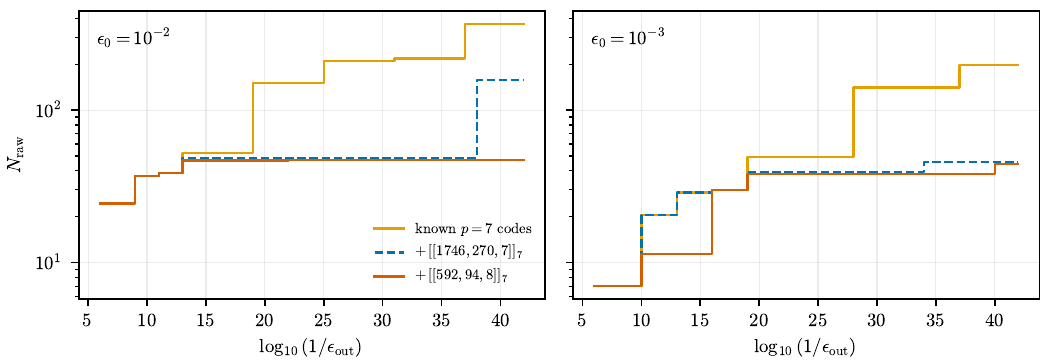}
\caption{Cost $\Nraw$ of reaching a target error at $p = 7$, starting from $\epsilon_0 = 10^{-2}$ (left) and $10^{-3}$ (right), for the best protocol built from known $p = 7$ codes, and for the best protocol that may also use $\code{1746}{270}{7}{7}$ or $\code{592}{94}{8}{7}$. The steps occur where the optimal protocol adds a round or changes a code. The curve for $\code{1746}{270}{7}{7}$ assumes three types of raw state of equal cost, and the known codes include the doubled $\code{20}{1}{4}{7}$, which also needs several types.}
\label{fig:cost}
\end{figure*}

Figure~\ref{fig:cost} shows the cost against the target. Up to targets of about $10^{-15}$ the large codes change the cost little, except for $\code{592}{94}{8}{7}$ from $\epsilon_0 = 10^{-3}$. At lower targets the cost with known codes keeps growing, while the cost with $\code{592}{94}{8}{7}$ stays nearly flat, so that at $10^{-40}$ it is lower by a factor of 4.4 to 7.8.

Since a power of $Z$ is a Pauli operator, a round can correct errors of weight $t < d/2$ instead of discarding the block, although this lowers the order of suppression from $d$ to $d-t$. Moreover, the blocks can be sorted by the weight of the correction, and the outputs of those with larger corrections fed back as inputs. For the codes here, both options together lower the cost by at most about 1\%, since distance-3 codes miscorrect too many double errors, and a recycled output replaces only one of $n$ inputs.

The Clifford gates also add to the cost of a round. With a Reed--Muller encoder that acts one axis at a time, a round of $\code{1746}{270}{7}{7}$ needs about 100 two-qudit gates per output. The protocols built on $\code{592}{94}{8}{7}$ use between 117 and 179 Clifford gates per final output over all rounds. Table~\ref{tab:combined} shows that a smaller $\Nraw$ still means a lower total cost even when a raw magic state costs only one Clifford gate.

At the other primes the gains are smaller. At $10^{-2}\to10^{-30}$, $\code{237}{52}{6}{17}$ has an $\Nraw$ 1.5 times smaller than the best protocol built from the known $p = 17$ codes and the Reed--Solomon codes of Sec.~\ref{sec:rs} at $p = 17$. The level-set codes of Sec.~\ref{sec:levelsets} do not lower the cost at such targets. Since $\Pacc \approx (1-\epsilon)^n$ for a large code, a code with $n \approx 10^5$ is useful only once the input error is near $10^{-5}$, and at $p \ge 17$ the Reed--Solomon codes reach $10^{-30}$ before that. At $10^{-3}\to10^{-30}$ the level-set codes at $p = 11$ and 13 lower $\Nraw$ by factors of 1.13 and 1.02 over the best protocol from known codes and the Reed--Solomon family, and those at $p \ge 17$ are not used.

\begin{table*}[t]
\centering
\caption{The protocols behind the last column of Table~\ref{tab:savings}, with their $\Nraw$. The baseline of the last row uses the doubled $\code{20}{1}{4}{7}$, which needs several types of raw state.}
\label{tab:protocols}
\begin{ruledtabular}
\begin{tabular}{l|cccc}
$\epsilon_0 \to$ target & known codes & $\Nraw$ & with $\code{592}{94}{8}{7}$ & $\Nraw$ \\
\colrule
$10^{-2}\to10^{-15}$ & $\code{7}{1}{3}{7}\to\code{7}{1}{3}{7}$ & 52.6 & $\code{6}{1}{2}{7}\to\code{592}{94}{8}{7}$ & 46.7 \\
$10^{-2}\to10^{-30}$ & $\code{7}{1}{3}{7}\to\code{28}{1}{5}{7}$ & 210.3 & $\code{7}{1}{3}{7}\to\code{592}{94}{8}{7}$ & 47.3 \\
$10^{-3}\to10^{-15}$ & $\code{28}{1}{5}{7}$ & 28.8 & $\code{592}{94}{8}{7}$ & 11.4 \\
$10^{-3}\to10^{-30}$ & $\code{7}{1}{3}{7}\to\code{20}{1}{4}{7}$ & 141.0 & $\code{6}{1}{2}{7}\to\code{592}{94}{8}{7}$ & 38.1 \\
\end{tabular}
\end{ruledtabular}
\end{table*}

\begin{table}[t]
\centering
\caption{Reduction factor in $\Nraw$, the value for the best protocol built from known $p = 7$ codes divided by the value for the protocol that may also use the given code. ``Three types'' assumes raw $\ket{U}$, $\ket{U^2}$ and $\ket{U^3}$ of equal cost and error, and ``raw $\ket{U}$ only'' makes $\ket{U^2}$ and $\ket{U^3}$ by teleportation. The ``raw $\ket{U}$ only'' column uses the baseline with raw $\ket{U}$ only, which differs from the other in the last row alone, where it is $\code{6}{1}{2}{7}\to\code{29}{1}{6}{7}$ with $\Nraw = 175$ against 141.}
\label{tab:savings}
\begin{ruledtabular}
\begin{tabular}{l|ccc}
 & \multicolumn{2}{c}{$\code{1746}{270}{7}{7}$} & \\
\cline{2-3}
$\epsilon_0 \to$ target & three types & raw $\ket{U}$ only & $\code{592}{94}{8}{7}$ \\
\colrule
$10^{-2}\to10^{-15}$ & $1.08\times$ & $1.00\times$ & $1.13\times$ \\
$10^{-2}\to10^{-30}$ & $4.32\times$ & $2.00\times$ & $4.44\times$ \\
$10^{-3}\to10^{-15}$ & $1.00\times$ & $1.00\times$ & $2.53\times$ \\
$10^{-3}\to10^{-30}$ & $3.60\times$ & $2.00\times$ & $3.70\times$ \\
\end{tabular}
\end{ruledtabular}
\end{table}

\begin{table}[t]
\centering
\caption{Reduction factor in total cost over the best protocol built from known $p = 7$ codes, when one raw magic state costs $R$ two-qudit Clifford gates. $\code{1746}{270}{7}{7}$ is taken with all three types of raw state and encoded on the full grid, and $\code{592}{94}{8}{7}$ with the encoder of Sec.~\ref{sec:paired}.}
\label{tab:combined}
\begin{ruledtabular}
\begin{tabular}{l|cccc}
$\epsilon_0 \to$ target & $R=1$ & $R=10$ & $R=100$ & $R=10^4$ \\
\colrule
$\code{1746}{270}{7}{7}$ & & & & \\
\quad $10^{-3}\to10^{-15}$ & $1.00\times$ & $1.00\times$ & $1.00\times$ & $1.00\times$ \\
\quad $10^{-3}\to10^{-30}$ & $2.62\times$ & $3.23\times$ & $3.55\times$ & $3.60\times$ \\
\quad $10^{-2}\to10^{-30}$ & $3.24\times$ & $3.92\times$ & $4.27\times$ & $4.32\times$ \\
$\code{592}{94}{8}{7}$ & & & & \\
\quad $10^{-3}\to10^{-15}$ & $1.07\times$ & $1.87\times$ & $2.41\times$ & $2.53\times$ \\
\quad $10^{-3}\to10^{-30}$ & $3.19\times$ & $3.53\times$ & $3.68\times$ & $3.70\times$ \\
\quad $10^{-2}\to10^{-30}$ & $3.80\times$ & $4.22\times$ & $4.41\times$ & $4.44\times$ \\
\end{tabular}
\end{ruledtabular}
\end{table}

\section{Monte Carlo validation}
\label{sec:mc}
Every number in Sec.~\ref{sec:engine} comes from one computation, so we test it against independent sampling of the same noise model. The sampler draws the error on each input, applies the acceptance rule of Sec.~\ref{sec:background} exactly, and records the failed outputs. For large codes, where errors are rare, the sampler draws the number of errors from the binomial distribution and then only their positions and values.

The small codes can be tested directly, since the sampler sees failures at every rate. For $\code{8}{1}{2}{3}$, $\code{44}{5}{3}{7}$ and $\code{18}{5}{4}{23}$, the sampled $\Pacc$ and $\eout$ agree with the exact curves at $\epsilon = 0.2$, 0.1, 0.05 and 0.02, with at least $10^8$ shots per point. All deviations are below 1.7 standard~deviations, where the errors on $\eout$ use the observed spread of the number of wrong outputs per accepted block.

\subsection{Large codes and one-sided thresholds}
For the large codes such a direct test is not possible. Acceptance falls as $(1-\epsilon)^n$, almost every accepted block is error-free, and the sampler sees no failures at the rates of interest. In our runs no accepted block contained any error at all, so these runs test the acceptance rule, and the bound below rests on the count of accepted blocks.

Note that a run with no failures still gives an upper limit on $\eout$. With $N$ accepted blocks and no failed output, the error per output is below $3/N$ at 95\% confidence, since a larger error would give at least one failure with a probability above 95\% \cite{hanley1983}. We use this limit without any factor for the fraction of outputs that a failing block corrupts, since the value of that fraction from the weight-$d$ logical operators holds only at leading order. If $3/N < \epsilon$, then $\eout < \epsilon$ at 95\% confidence. This gives a lower limit on the threshold if $\eout(\epsilon) - \epsilon$ changes sign only once for $\epsilon > 0$. We assume this single sign change, which is the usual shape of a distillation curve.

\begin{table}[t]
\centering
\caption{Threshold bounds $\epsilon^*_{\mathrm{lb}}$ and one-sided sampling results. At the input error $\epsilon$, $N$ blocks were accepted with no failure, which bounds $\eout$ at 95\% confidence, and $N_{\mathrm{exp}}$ is the number of shots times $(1-\epsilon)^n$.}
\label{tab:mc}
\begin{ruledtabular}
\begin{tabular}{l|cccccc}
code & $\gamma$ & $\epsilon^*_{\mathrm{lb}}$ & $\epsilon$ & $N$ & $N_{\mathrm{exp}}$ & $\eout$ \\
\colrule
$\code{296}{65}{6}{19}$ & 0.846 & $3.60\%$ & $3.75\%$ & 470 & 488 & $<0.64\%$ \\
$\code{424}{105}{6}{23}$ & 0.779 & $2.69\%$ & $4.0\%$ & 196 & 176 & $<1.6\%$ \\
$\code{666}{175}{6}{29}$ & 0.746 & $1.84\%$ & $2.5\%$ & 231 & 266 & $<1.3\%$ \\
$\code{766}{195}{7}{31}$ & 0.703 & $2.09\%$ & $2.4\%$ & 213 & 222 & $<1.5\%$ \\
$\code{1746}{270}{7}{7}$ & 0.959 & $0.370\%$ & $0.7\%$ & 461 & 471 & $<0.66\%$ \\
$\code{1756}{260}{7}{7}$ & 0.982 & $0.368\%$ & $0.7\%$ & 764 & 703 & $<0.40\%$ \\
$\code{592}{94}{8}{7}$ & 0.885 & $1.47\%$ & $2.2\%$ & 403 & 401 & $<0.75\%$ \\
\end{tabular}
\end{ruledtabular}
\end{table}

Table~\ref{tab:mc} summarizes the runs. Every code has $\eout < \epsilon$ at an input error above its threshold bound $\epsilon^*_{\mathrm{lb}}$, by a factor between 1.04 and 1.9, so at 95\% confidence none of the bounds is tight. A further run of $\code{296}{65}{6}{19}$ at $3.5\%$, below its bound, gave 20,887 accepted blocks and no failures. Since every accepted block is error-free, $N$ equals the number of error-free shots, which is a binomial count with mean $N_{\mathrm{exp}}$, and this tests the sampler. The largest deviations among the eight runs are $+2.3$ and $-2.1$ standard deviations, and over their 51 seeds $\chi^2 = 48.0$. To narrow the threshold from above, one would need a sampler that draws accepted error patterns directly.

\subsection{Correlated outputs}
\begin{figure}[t]
\centering
\includegraphics[width=\columnwidth]{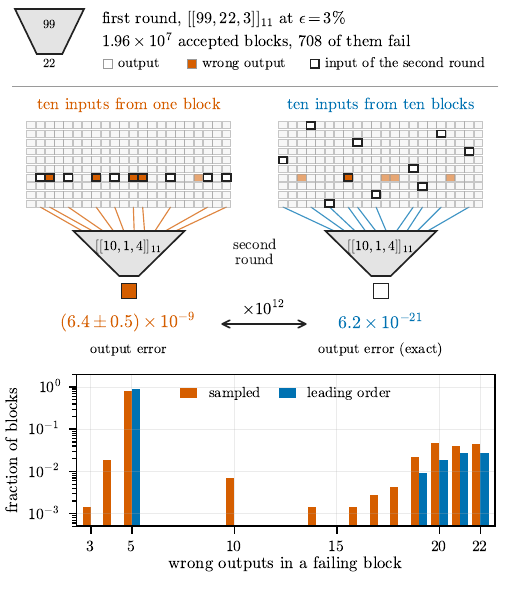}
\caption{Correlated outputs for $\code{99}{22}{3}{11}$ feeding $\code{10}{1}{4}{11}$ with 10 of its 22 outputs, at $\epsilon = 3\%$. Top: the two ways of choosing the ten inputs of a second-round block. Each row of squares is one first-round block, and the patterns of wrong and chosen outputs are examples. Bottom: number of wrong outputs in a failing first-round block.}
\label{fig:corr}
\end{figure}

The outputs of one block do not fail independently. For these tests we use small codes at $p = 11$, where exact enumeration is possible. These are the punctured Reed--Muller codes $\code{99}{22}{3}{11}$ and $\code{111}{10}{6}{11}$ from the searches of Sec.~\ref{sec:negative}, and $\code{10}{1}{4}{11}$, which follows from the Reed--Solomon construction of Sec.~\ref{sec:rs} at $p = 11$. In $\code{99}{22}{3}{11}$, 100 of the 109 classes of weight-3 logical operators act on 5 outputs, and the other 9 act on 19 to 22 outputs, so a failing block has several wrong outputs. Figure~\ref{fig:corr} compares the leading-order prediction with a run of $4\times10^{8}$ shots at $\epsilon = 3\%$, in which 708 of the $1.96\times10^{7}$ accepted blocks fail. The failing blocks have more wrong outputs on average than at leading order, 7.5 against 6.3, and 14 of them have fewer than 5, which no weight-3 logical operator produces, so errors of higher weight already contribute at this rate.

This matters when the outputs feed a second round, here $\code{10}{1}{4}{11}$ taking 10 of the 22 outputs. If the ten inputs of a second-round block come from one first-round block, the failures cluster. A direct simulation of as many second-round blocks as there are accepted first-round blocks sees no failure, and none is expected at this rate. We thus condition on the failing first-round blocks, since only they can feed a failing second-round block, and for each of them we enumerate all choices of 10 of its 22 outputs. This gives the exact probability $q_i$ that the second round accepts and fails, and the rate per second-round block
\begin{equation}
\epsilon^{(2)}_{\mathrm{same}} = \frac{1}{N_{\mathrm{acc}}}\sum_{i} q_i = (6.4 \pm 0.5)\times 10^{-9},
\end{equation}
where the sum runs over the failing blocks and the error comes from a bootstrap over these blocks with Poisson weights \cite{efron1979}, which includes the uncertainty in their number. With the ten outputs in a random order instead of sorted, the same failing blocks give $(6.6 \pm 0.4)\times 10^{-9}$. Thus the effect of the order of the outputs within the second-round block is not larger than the block-sampling error. No single block dominates the sum, although the blocks with 10 or more wrong outputs give most of it.

Dividing by the accepted second-round blocks instead changes the rate by less than $10^{-4}$ of its value. The rate is below the first-round block error, since the second round accepts few of the choices drawn from a failing block, and few of those fail. However, it is about $10^{12}$ times the prediction for independent inputs. Drawing the ten inputs from different blocks removes the clustering. A run in which every first-round output is used once, in a random second-round block, sees no failure in $4.3\times10^{7}$ blocks, consistent with the exact value of $6.2\times10^{-21}$ for independent inputs. In that run the second-round blocks are not fully independent, so its upper limit is only a consistency check. A factory should thus assign the outputs of each block to different blocks of the next round. That the inputs of a round must be independent is a standard requirement of multi-output distillation \cite{bravyi2012,jones2013}, and this test measures how much is lost without it. The outputs of the last round also fail together, so a computation that consumes them sees the error per output that we quote, but not independent~errors.

\subsection{Number of weight-8 logical operators}
\label{sec:census}
The leading-order estimate neglects the logical operators of weight above $d$. It is accurate only if these are about as numerous as Eq.~\eqref{eq:window} predicts for random words on the output-class columns. We tested this at weight 8 for $\code{1746}{270}{7}{7}$, the code whose reductions in Sec.~\ref{sec:bounds} equal the leading-order estimate. Exact enumeration is out of reach, so we used Stern-type information-set decoding over $\F_7$ \cite{stern1989,prange1962,canteaut1998,peters2010} and estimated the total by capture and recapture \cite{chapman1951,seber1982}. Two sets of searches each found all 46 classes of weight 7, and this calibrates the method. Together they found 7317 distinct classes of weight-8 words on the 402 output-class columns that are not outputs, which is a lower bound on their number $N_8$, and their overlap gives $N_8 = 7{,}900 \pm 200$. The uncertainty covers the estimates from other divisions of the searches. The estimator assumes that every class is equally likely to be found, which information-set decoding does not guarantee. The estimate agrees with the 7,904 classes that Eq.~\eqref{eq:window} predicts, so at weight 8 the logical operators are as numerous as the estimate~assumes. At weight 7 the same equation predicts 27 classes, against the 46 found, and part of this excess comes from structured classes that act on few outputs, which the equation does not model.

\subsection{Biased and dephasing noise}
\label{sec:bias}
Real hardware does not produce all powers of $Z$ equally, so we test the uniform assumption of Sec.~\ref{sec:background} \cite{aliferis2008,tuckett2018}. We keep the error rate $\epsilon$ and change only which power of $Z$ an error carries. In the single-power model, an error is $Z^{a}$ with probability
\begin{equation}
P(a) = b\,\delta_{a,a_0} + \frac{1-b}{p-1}, \qquad a = 1,\dots,p-1 ,
\end{equation}
so that a fraction $b$ of the errors carries a chosen power $a_0$ and the rest is uniform. Thus $b = 0$ is the uniform model, and $b = 1$ gives only $Z^{a_0}$. For $\code{7}{1}{3}{7}$ at $1\%$ and $b = 0.9$, the exact $\eout$ is the same whichever power $a_0$ is chosen. At $3\%$ with $4\times10^6$ shots the sampled and exact $\eout$ agree within one standard deviation for $b = 0$, 0.5 and 1.

For $\code{111}{10}{6}{11}$ we found every accepted weight-6 vector by a \textsc{MitM} search. Each vector is split into its lowest and highest three positions, and the two halves are matched. As a test of the routine, it also returns all weight-4 logical operators of $\code{44}{5}{3}{7}$. For $\code{111}{10}{6}{11}$ there are 3780 classes of weight-6 logical operators, each of which acts on exactly 2 of the 10 outputs, so the leading-order $\eout$ under any bias is an exact sum over their coefficient~patterns.

Small phase errors produce $Z$ and $Z^{-1}$ equally, so the physical bias is toward a pair $\{a_0, -a_0\}$. We define the pair bias in the same way, with probability $b$ split evenly between $a_0$ and $-a_0$ and probability $1-b$ uniform over all nonzero powers. Under full pair bias, $b = 1$, a failure needs a logical operator whose coefficients all lie in $\{+1,-1\}$ up to a common scale. We search for such vectors by a \textsc{MitM} search, which we checked against brute force on $\code{44}{5}{3}{7}$ at weights 3, 4 and 5.

Table~\ref{tab:bias} gives the resulting effective distances. In $\code{111}{10}{6}{11}$ the search finds none below weight 9. At weight 9 there are 45 classes whose nonzero coefficients are all equal, all of them logical, so under full pair bias this distance-6 code behaves like a distance-9 code. For any $b < 1$ every power still occurs and the distance remains 6. For $\code{1746}{270}{7}{7}$ none of the 46 classes of weight 7 has this form, while 6 of the weight-8 classes found by the search of Sec.~\ref{sec:census} do. For $\code{296}{65}{6}{19}$ the search finds none up to weight 6, so its weight-6 term also vanishes under full pair bias. For this code we also listed all 7435 classes of weight-6 logical operators with an exact \textsc{MitM} search, which gives the remaining entries of Table~\ref{tab:bias}.

\begin{table}[t]
\centering
\caption{Effect of biased noise. Columns 2 to 7 give the leading-order $\eout$ divided by its value in the uniform model, so that a value above one means a larger $\eout$. The last column gives the effective distance $d_{\mathrm{eff}}$ under full pair bias, $b = 1$. For the paired-cap codes in the last three rows, the $\ket{U^{-1}}$ inputs are raw $\ket{U}$ conjugated by $|x\rangle \to |{-x}\rangle$, with no twirl.}
\label{tab:bias}
\setlength{\tabcolsep}{2.2pt}
\begin{ruledtabular}
\begin{tabular}{@{}l|ccccccc@{}}
 & \multicolumn{3}{c}{pair bias, $b$} & & \multicolumn{2}{c}{single power, $b$} & \\
\cline{2-4}\cline{6-7}
code & 0.5 & 0.9 & 1 & deph. & 0.5 & 0.9 & $d_{\mathrm{eff}}$ \\
\colrule
$\code{111}{10}{6}{11}$ & 0.751 & 0.073 & 0 & 0.825 & 0.70 & 0.019 & 9 \\
$\code{1746}{270}{7}{7}$ & 0.777 & 0.147 & 0 & 0.773 & 1.8 & 2.5 & 8 \\
$\code{296}{65}{6}{19}$ & 0.980 & 0.511 & 0 & 0.865 & 1.16 & 0.94 & $\ge 7$ \\
\colrule
$\code{592}{94}{8}{7}$ & 9.91 & 120 & 208 & 9.72 & 141 & 4,979 & 8 \\
$\code{596}{90}{8}{7}$ & 61.1 & 892 & 1,548 & 59.2 & 1,554 & 57,681 & 8 \\
$\code{606}{80}{8}{7}$ & 85.3 & 1,259 & 2,187 & 82.6 & 2,280 & 84,731 & 8 \\
\end{tabular}
\end{ruledtabular}
\end{table}

The ratios in Table~\ref{tab:bias} are the same for every pair $\{a_0,-a_0\}$, which provides a check on the computation. They must be the same, because scaling a vector by $s$ maps the pair $\{a_0,-a_0\}$ to $\{sa_0,-sa_0\}$, and the set of accepted vectors is closed under scaling. The ratios describe a single round whose inputs are raw states. When a code is used in a later round of a protocol, its inputs are outputs of an earlier round, and their error distribution is set by the earlier code and not by the raw bias.

As an illustrative dephasing model we take a small random phase kick generated by the number operator, $e^{i\theta\hat n}$ with $\hat n|a\rangle = a|a\rangle$. To leading order in the kick, its Pauli decomposition after twirling spreads the error over all powers in proportion to $1/\sin^2(\pi a/p)$ and favors $\pm1$ about five times over $\pm3$ at $p = 7$. Whether a given platform follows this law depends on its hardware. For the first three codes of Table~\ref{tab:bias} the leading-order $\eout$ falls by only 14 to 23 percent under this model. For these codes the uniform model is thus slightly conservative for dephasing and pair bias, and full pair bias removes the leading-order term entirely. Bias toward a single power can instead raise $\eout$. It does so for $\code{1746}{270}{7}{7}$, because several of its weight-7 classes have mostly equal coefficients, while it lowers $\eout$ for $\code{111}{10}{6}{11}$ (Table~\ref{tab:bias}).

The paired-cap codes behave in the opposite way. Their weight-8 logical operators include the pairs $(u,-u)$ of Sec.~\ref{sec:paired}, and in many of them every coefficient is $\pm c$ for a single $c$. This holds for 1,388 of the 3,002 classes of $\code{592}{94}{8}{7}$ and for all 560 classes of $\code{606}{80}{8}{7}$. Under full pair bias such an operator is $3^7$ times more likely than in the uniform model, so phase bias raises the leading-order $\eout$ of these codes (Table~\ref{tab:bias}). The twirl of Sec.~\ref{sec:background} removes this sensitivity. At $p = 7$, a random choice among the three Clifford gates $|x\rangle \to |sx\rangle$ that fix $U$, and among the three that map it to $U^{-1}$, makes any noise that is symmetric under $Z \to Z^{-1}$ exactly uniform. With this twirl of the raw states, our results for the paired-cap codes hold for such noise.

\section{Discussion}
\label{sec:discussion}
In this work, we have shown that small codes with sublogarithmic overhead exist at $p = 7$, 17 and 19. At every prime $p \ge 23$, the Reed--Solomon codes of \cite{krishna2019,saha2025} already reach it with fewer than $p$ qudits. In our searches, punctured Reed--Muller codes of comparable size do not reach $\gamma < 1$ at $p = 3$, 11 and 13. At $p = 11$ and 13, zero sets of cubics and quartics give $\gamma < 1$ with $n$ above $10^4$, and $\gamma < 1$ follows from a short argument with no search. At $p = 7$, the paired-cap code $\code{592}{94}{8}{7}$ is the strongest result. It needs only one type of raw magic state, and its threshold is at least $1.47\%$ in our noise model. It also needs fewer raw states than the best protocol from known $p = 7$ codes at every pair of input error and target in Table~\ref{tab:savings}.

The exact curves show that the quantities usually quoted, $A_d/k$ and leading-order thresholds, can be off by large factors. The exponent $\gamma$ alone is also a poor guide. The level-set codes have the smallest $\gamma$ at their primes, and yet at $p \ge 17$ no protocol uses them down to $10^{-60}$. The Monte Carlo tests confirm the exact curves where they can be tested, and for the large codes they give one-sided threshold statements at 95\% confidence, under the assumption that $\eout(\epsilon) - \epsilon$ changes sign only~once.

These results have three practical consequences. First, the outputs of one block must be assigned to different blocks of the next round. Second, the effect of phase bias depends on the code. For the three codes without paired exponents that we tested, the uniform model slightly overestimates the leading-order $\eout$ under our dephasing model. In the limit of full phase bias their effective distance exceeds the nominal one, which hardware with strongly biased noise could use \cite{aliferis2008,tuckett2018,bonillaataides2021}. For the paired-cap codes, phase bias raises $\eout$ unless the raw states are twirled as in Sec.~\ref{sec:background}. Third, bias toward a single power can raise $\eout$ for either kind of code.

Open problems include exponent-weighted codes at $p = 3$, 11 and 13, larger sets $Y$ for the paired-cap construction, where $|Y| = 50$ would give $\code{586}{100}{8}{7}$ with $\gamma = 0.850$, sampling methods that bound thresholds from above, and the effect of noisy Clifford gates. A late gate fault can corrupt an output without changing the syndrome, which adds a constant term, $\eout \approx c\,\epsilon^d + a_g\,p_g$ with $p_g$ the gate error rate. A detected gate fault also rejects the block, so a round with $G$ gates loses a factor of about $(1-p_g)^G$ in acceptance. With the 6,058 gates of the paired-cap encoder, our results thus assume Clifford gates with $p_g$ well below $10^{-4}$, that is, gates that are themselves protected by an error-correcting code. The next step is a circuit-level simulation with noisy Clifford gates, which would give $a_g$ and the loss in acceptance for every code in this work. Since the encoders and the syndrome measurements are Clifford circuits, the propagation of Pauli faults through them can be sampled with a qudit stabilizer simulator such as sdim \cite{sdim}.

Sublogarithmic overhead is thus not only an asymptotic property. At $p = 7$ it is reached with a few hundred qudits, and it lowers the number of raw magic states needed for the low output errors of long computations. At $\eout = 10^{-15}$, however, the gain over the best known codes is at most about 2.5 times, so the advantage of $\gamma < 1$ grows as the target error falls. Whether these factors survive in a real factory depends on the noise of the Clifford gates, which our model does not include, and this is the main open question for practical use.

\begin{acknowledgments}
We thank Ruth Van de Water for her guidance throughout this work, and the Berea College Department of Physics for supporting it as an independent study.
HL was supported by the U.S.\ Department of Energy, Office of Science, National Quantum Information Science Research Centers, Superconducting Quantum Materials and Systems Center (SQMS), under Contract No.~89243024CSC000002.
This work was produced by Fermi Forward Discovery Group, LLC under Contract No.~89243024CSC000002 with the U.S.\ Department of Energy, Office of Science, Office of High Energy Physics.
\textsc{Claude} was used to assist with code development, drafting, and editorial review.
\end{acknowledgments}

\section*{Data availability}
The code, the catalog of codes, the run data, and the scripts behind the figures and tables of this paper are available at \mbox{\url{https://github.com/hlammiv/qudit_msd_search}}.

\appendix
\section{Low-weight words of \texorpdfstring{$\RM_7(20,4)$}{RM7(20,4)}}
\label{app:rm20}
The distance proofs of Sec.~\ref{sec:codes} use the words of low weight of $\RM_7(20,4)$, the dual of $\RM_7(3,4)$ on $\F_7^{\,4}$. A set of $w$ points carries such a word exactly when the $35\times w$ evaluation matrix of the cubics on it has a null vector, with no zero entry if the word has full support.

\begin{lemma}[Words of weight at most 9]
\label{lem:rm20}
Every word of $\RM_7(20,4)$ of weight at most 7 is supported on an affine line, and on that line it is a polynomial of degree at most 2 in the line parameter. Every word of weight 8 or 9 is supported in an affine plane. Words of weight 8 lie on the 8 points of an ellipse or on two lines of four points.
\end{lemma}

On a line the words are those of $\RM_7(2,1)$, with weight 5, 6 or 7 when the quadratic has two, one or no roots in $\F_7$. Since $\F_7^{\,4}$ has 137,200 lines and 139,650 planes, the numbers $W_w$ of words of weight $w$ are
\begin{equation}
\begin{aligned}
W_5 &= 17{,}287{,}200, & W_6 &= 11{,}524{,}800,\\
W_7 &= 18{,}110{,}400, & W_8 &= 436{,}272{,}744{,}600,\\
W_9 &= 9{,}202{,}538{,}394{,}000.
\end{aligned}
\end{equation}
The lemma is the finite-field form of a classical statement on points that fail to impose independent conditions on cubics \cite{eisenbud1996,hotchkiss2017}. The classical statement does not cover 9 points, so we prove the lemma over $\F_7$ by enumeration, which also gives the counts above.

Up to an affine map, a set of $w$ points whose affine span has dimension $j$ contains the points $0, e_1, \dots, e_j$. Weights below 5 are excluded by the minimum distance. For $w \le 7$, and for $w = 8$ and 9 in a plane, we test every such set for a full-support null vector. For spans 3 and 4 at $w = 8$ and 9 the sets are too many to test one by one, up to $1.4\times10^{12}$. We reduce them by a collision search on the row-reduced evaluation matrix, which keeps every set that carries a full-support word, and an exact null space of each remaining set shows that none carries one.

We give the steps for $\code{1756}{260}{7}{7}$. The other $d = 7$ codes of Table~\ref{tab:p7} are treated in the same way. The proof of $d = 7$ has four steps. An exhaustive search excludes logical operators of weight 5 or less in the full code, and a \textsc{MitM} search on the output-class columns excludes weight-6 logical operators there. Any other weight-6 logical operator has a part outside the output class, which is a word of $\RM(20,4)$ up to the nonzero factor $(g-1)(g-6)$. This part has weight 5 or 6, with at most one further qudit in the output class, and it lies on a line. None of the 1,197,504 words of weight 5 and 6 on lines outside the output class extends to a vector of $\ker G_0$. Finally, we exhibit a logical operator of weight 7.

At weight 7 this part has weight 5, 6 or 7, with at most two, one or no qudits in the output class. The same test on the words on lines of these three weights, together with a search on the output-class columns, finds all weight-7 logical operators. At weights 8 and 9 it lies in a plane, which bounds the number of logical operators by $9.5\times10^{16}$ and $1.1\times10^{20}$ for $\code{1746}{270}{7}{7}$, against about $10^{23}$ and $10^{26}$ from the Singleton bound. This gives the threshold bounds of Table~\ref{tab:p7}.

\bibliography{refs}
\end{document}